\documentclass[11pt]{article}

\usepackage{enumerate}
\usepackage{fullpage}
\usepackage{natbib}
\usepackage{ifthen}
\usepackage{xcolor}
\usepackage{amsmath,amssymb,amsthm}
\usepackage[colorlinks=true,linkcolor=blue!60!black,citecolor=teal!70!black,urlcolor=blue!60!black]{hyperref}

\newtheorem{lemma}{Lemma}[section]
\newtheorem{definition}{Definition}[section]
\newtheorem{theorem}{Theorem}[section]
\newtheorem{proposition}{Proposition}[section]

\newcommand{\expect}[2][]{\mathbf{E}\ifthenelse{\not\equal{}{#1}}{_{#1}}{}\!\left[#2\right]}
\newcommand{\ind}[1]{\mathbf{1}\!\left\{#1\right\}}

\newcommand{\reals}{\mathbb{R}}
\newcommand{\budget}{B}
\newcommand{\sbudget}{\tilde{\budget}}
\newcommand{\val}{v}
\newcommand{\vals}{\mathbf{\val}}
\newcommand{\valsmi}[1][i]{\vals_{-#1}}
\newcommand{\vali}[1][i]{\val_{#1}}
\newcommand{\alloc}{x}
\newcommand{\allocs}{\mathbf{\alloc}}
\newcommand{\alloci}[1][i]{\alloc_{#1}}
\newcommand{\avallocs}{\bar{\allocs}}
\newcommand{\avalloci}[1][i]{\bar{\alloc}_{#1}}
\newcommand{\price}{p}
\newcommand{\prices}{\mathbf{\price}}
\newcommand{\pricei}[1][i]{\price_{#1}}
\newcommand{\avpricei}[1][i]{\bar{\price}_{#1}}
\newcommand{\wal}{w}
\newcommand{\wals}{\mathbf{\wal}}
\newcommand{\wali}[1][i]{\wal_{#1}}
\newcommand{\poly}[1][\wals]{\mathcal{P}(#1)}
\newcommand{\clinch}{\mathcal{C}}
\newcommand{\fstar}{f^*}
\newcommand{\mech}{\mathcal{H}_{\fstar}}

\DeclareMathOperator{\EFOW}{EFO^{\mathit{W}}}
\DeclareMathOperator{\Welf}{Welfare}
\DeclareMathOperator{\logp}{\ln_+}

\begin{document}

\begin{titlepage}
\pagenumbering{gobble}
\title{\Large Hyperbolic Budget Clinching}

\author{
  Bach Q. Ha%
  \thanks{Microsoft Corporation (\texttt{bach.ha@microsoft.com}).}
}
\date{December 2026}
\maketitle

\begin{abstract}
We consider prior-free welfare maximization in position auctions when agents share a common public budget $\budget>0$.
Against the envy-free optimal welfare benchmark $\EFOW$, \citet{DHH-13} showed that the polyhedral clinching auction
\citep{GMP-15} achieves a tight $2$-approximation. We introduce {\em Hyperbolic Budget Clinching}, which averages the
allocations and payments of polyhedral clinching over virtual budgets $\alpha\budget$, weighted by a shifted hyperbolic
density $\fstar(\alpha)=(\alpha+b)^{-1}$ of mean $1$ on $[0,A]$ ($b=\frac{1}{e-2}$, $A=1+b$). Each agent pays the
deterministic averaged payment. Because $\expect[\fstar]{\alpha}=1$, no payment ever exceeds $\budget$ even though some
virtual budgets are larger than $\budget$, and the averaged mechanism remains feasible, incentive compatible,
individually rational, budget respecting, and envy-free.

Our main result shows that for every $j$, the top $j$ agents obtain at least a $1-\frac{1}{e}$ fraction of their total
allocation in any sorted feasible envy-free allocation, yielding an $\frac{e}{e-1}\approx 1.582$-approximation to
$\EFOW$ for all $n\ge 2$ and all position environments. The key step bounds the integral of the top agent's logarithmic
allocation loss over all virtual budgets using the benchmark's minimum envy-free payment. We also show that $\fstar$ is
uniquely optimal for the resulting optimization problem, and give a position-auction family with a limiting
approximation ratio of approximately $1.570$ (within $0.76\%$ of $\frac{e}{e-1}$).
\end{abstract}
\end{titlepage}
\newpage
\pagenumbering{arabic}

\section{Introduction and Preliminaries}
\label{sec:intro}

We consider prior-free welfare maximization in position auctions when risk-neutral agents have a common public budget
$\budget>0$. Even for a single item, no incentive compatible, individually rational, budget respecting mechanism with
non-negative payments can guarantee a constant fraction of unconstrained optimal welfare \citep[arXiv Lemma~2.2]{DPL-14}.
To study budgeted welfare, \citet{DHH-13} introduced the envy-free optimal welfare benchmark $\EFOW$ and showed that the
polyhedral clinching auction \citep{GMP-15} (generalizing the multi-unit clinching auction of \citealp{DLN-12}) achieves
a $2$-approximation to $\EFOW$ in all position environments \citep[arXiv Theorem~4.3]{DHH-13}. This factor of $2$ is
tight for standard clinching even for a single item.

In this note, we show that averaging clinching over {\em virtual budgets} $\alpha\budget$ (including virtual budgets
above $\budget$) against a unit-mean shifted hyperbolic density $\fstar(\alpha)$ improves this bound from $2$ to
$\frac{e}{e-1}\approx 1.582$. Because each agent pays only the deterministic averaged payment and
$\expect[\fstar]{\alpha}=1$, no payment ever exceeds $\budget$, while feasibility, IC, IR, and envy-freedom are all
preserved. Our main theorem (Theorem~\ref{thm:main}) shows that the resulting mechanism, {\em Hyperbolic Budget Clinching},
guarantees that for every $j$, the top $j$ agents get at least a $1-\frac{1}{e}$ fraction of their combined allocation in
any sorted feasible envy-free allocation, which immediately gives the $\frac{e}{e-1}$ welfare bound for all $n$ and all
position environments. We also show that $\fstar$ is uniquely optimal for the bound used in our proof
(Proposition~\ref{prop:unique}) and give a position-auction family whose limiting approximation ratio is approximately
$1.570$ (Proposition~\ref{prop:neartight}).

\subsection{Model, Benchmark, and Position Clinching}

We follow the model and notation of \citet[arXiv:1212.5766, \S2]{DHH-13}. There are $n \ge 2$ single-dimensional,
risk-neutral agents with private values $\vals=(\vali[1],\dots,\vali[n])\in\reals_{\ge 0}^n$ and a common public budget
$\budget>0$. A {\em position environment} is given by known monotone non-increasing position weights
$\wals=(\wali[1],\dots,\wali[n])$ with $1\ge\wali[1]\ge\dots\ge\wali[n]\ge 0$ and $\wali[1]>0$ (general positive weights
reduce to $\wali[1]=1$ by setting $\wals'=\wals/\wali[1]$, $\allocs'=\allocs/\wali[1]$, and $\vals'=\wali[1]\vals$, which
leaves payments and $\budget$ unchanged). Let $W_j=\sum_{i=1}^j\wali$ ($W_0=0$). A fractional allocation
$\allocs\in\reals_{\ge 0}^n$ is feasible if it lies in the symmetric, convex position polytope
\[
  \poly = \left\{\allocs\in\reals_{\ge 0}^n : \sum_{i\in S}\alloci\le W_{|S|} \;\; \forall S\subseteq\{1,\dots,n\}\right\}.
\]

A direct mechanism $(\allocs,\prices)$ maps reported values $\vals$ to a probability of service $\allocs(\vals)\in\poly$
and deterministic payments $\prices(\vals)\in\reals^n$.\footnote{As in \citet[\S2]{DHH-13}, we equate randomized
mechanisms with deterministic fractional assignments paired with deterministic payments; expected utility, IC, and IR
are evaluated in expectation over service, with a hard budget cap $\budget$ on every deterministic payment.} Agent $i$'s
utility on reports $\vals$ is $\vali\alloci(\vals)-\pricei(\vals)$ if $\pricei(\vals)\le\budget$ and $-\infty$ otherwise.
We require non-negative payments ($\pricei(\vals)\ge 0$), budget respecting (BR) ($\pricei(\vals)\le\budget$ for all $i$
and $\vals$), individually rational (IR) ($\vali\alloci(\vals)-\pricei(\vals)\ge 0$), incentive compatible (IC)
($\vali\alloci(\vals)-\pricei(\vals)\ge\vali\alloci(z,\valsmi)-\pricei(z,\valsmi)$ for all $i,\vals,z$), and envy-free
(EF) ($\vali\alloci(\vals)-\pricei(\vals)\ge\vali\alloci[j](\vals)-\pricei[j](\vals)$ for all $i,j,\vals$).

Without loss of generality, index agents in monotone non-increasing order of values $\vali[1]\ge\dots\ge\vali[n]\ge 0$
(with $\vali[n+1]=0$), breaking ties in a fixed priority order independent of values. By
\citet[arXiv:1212.5766, Lemma~2.1]{DHH-13}, a sorted allocation $\allocs\in\poly$ admits envy-free, IR, BR, non-negative
payments if and only if the minimum envy-free payment of the top agent satisfies
$\pricei[1]^{\min}(\allocs):=\sum_{j=1}^{n-1}\vali[j+1](\alloci[j]-\alloci[j+1])\le\budget$. We call such a sorted
$\allocs$ a {\em feasible envy-free allocation}. The envy-free optimal welfare benchmark is
\[
  \EFOW(\vals,\wals,\budget) = \max\left\{\sum_{i=1}^n\vali\alloci : \allocs\in\poly,\; \alloci[1]\ge\dots\ge\alloci[n]\ge 0,\; \pricei[1]^{\min}(\allocs)\le\budget\right\}.
\]

\paragraph{Position Clinching.}
Let $\clinch(\vals;\sbudget)=(\allocs(\vals;\sbudget),\prices(\vals;\sbudget))$ be the common-budget position clinching
auction \citep{GMP-15} characterized in \citet[arXiv \S4 and Appendix~A]{DHH-13}, run with budget $\sbudget>0$. For
$\sbudget=0$, define $\clinch(\vals;0)$ to be the equal-share zero-payment rule $\alloci=W_n/n$ and $\pricei=0$. Recall
from \citet[arXiv \S4.1]{DHH-13} the monotone non-increasing budget thresholds
\[
  B_j = P_j + \vali[j+1]\!\left(\frac{W_j}{j}-\wali[j]\right), \qquad
  P_j = \sum_{i=j}^{n-1}\vali[i+1](\wali[i]-\wali[i+1]) \qquad (j=1,\dots,n,\; B_n=P_n=0).
\]
For every $\sbudget>0$, let $\kappa(\sbudget):=\min\{j\in\{1,\dots,n\}:B_j<\sbudget\}$ denote the cutoff position (i.e.,
the highest-valued agent paying strictly less than $\sbudget$, with $\kappa(\sbudget)=1$ when $\sbudget>B_1$ and the
outcome is the unconstrained VCG allocation $\allocs=\wals$). To handle ties consistently in the continuous clock, fix
distinct positive constants $c_i$ matching the chosen priority order (larger $c_i$ for higher priority) and define the
outcome at any profile $\vals$ and $\sbudget>0$ as the limit of the clinching outcomes at perturbed values
$\vali+\varepsilon c_i$ as $\varepsilon\downarrow 0$, using the same priorities at every profile and budget.
Lower-priority agents in a tie therefore exit first, and the closed-form formulas of \citet[arXiv Appendix~A]{DHH-13}
ensure that the limit exists and preserves feasibility, IC, IR, BR, and EF.\footnote{Specifically, for any fixed $\vals$
and $\sbudget>0$, the perturbed ranks stabilize for small $\varepsilon$, every inequality $B_j\ge\sbudget$ persists
since the perturbation weakly increases $B_j$, and for $\kappa\ge 2$ the condition $B_\kappa<\sbudget\le B_{\kappa-1}$
forces $W_\kappa-\kappa\wali[\kappa]>0$ and $\vali[\kappa]>0$, so the closed-form clinching branches have finite limits
and agree at their transition; applying IC, IR, BR, and EF at the perturbed profiles and passing to the limit preserves
each property.} For fixed $\vals$, both $\allocs(\vals;\sbudget)$ and $\prices(\vals;\sbudget)$ are piecewise continuous
in $\sbudget$ with finitely many smooth pieces \citep[arXiv Appendix~A]{DHH-13}. Our proof uses four properties of
$\clinch(\vals;\sbudget)$ that follow directly from \citet{GMP-15} and \citet[arXiv:1212.5766, \S4 and Appendix~A]{DHH-13}:
\begin{description}
\item[(F1)] Under the fixed tie order, $\alloci[1](\vals;\sbudget)\ge\dots\ge\alloci[n](\vals;\sbudget)$, and for every
$j\in\{1,\dots,n\}$,
  \[
    \frac{1}{j}\sum_{i=1}^j\alloci(\vals;\sbudget) = \min\!\left(\alloci[1](\vals;\sbudget),\, \frac{W_j}{j}\right)
  \]
  (from \citealp[arXiv Theorems~4.1(b)--(d) and~4.2]{DHH-13}: for $j<\kappa(\sbudget)$ the top $j$ agents get the same
  share $\alloci[1](\vals;\sbudget)\le W_j/j$, while for $j\ge\kappa(\sbudget)$ they get total weight $W_j$ with
  $\alloci[1](\vals;\sbudget)\ge W_{\kappa(\sbudget)}/\kappa(\sbudget)\ge W_j/j$).
\item[(F2)] $\alloci[1](\vals;\sbudget)\ge W_{\kappa(\sbudget)}/\kappa(\sbudget)$ for all $\sbudget>0$
\citep[arXiv Theorem~4.2(b) and Appendix~A]{DHH-13}.
\item[(F3)] Whenever $\sbudget>0$ and $\kappa(\sbudget)\ge 2$, the top agent pays $\sbudget$ and clinches every unit at
a clock price at most $\vali[\kappa(\sbudget)]$, so
$\sbudget=\pricei[1](\vals;\sbudget)\le\vali[\kappa(\sbudget)]\alloci[1](\vals;\sbudget)$ \citep[from][arXiv Theorem~4.1(a)--(b) and Figure~1]{DHH-13}.
\item[(F4)] For every fixed $\sbudget\ge 0$ and every $\vals$, $\allocs(\vals;\sbudget)\in\poly$, and
$\clinch(\cdot;\sbudget)$ is IC, IR, satisfies
$0\le\pricei(\vals;\sbudget)\le\sbudget$ (\citealp[arXiv Lemma~3.4]{GMP-15}; \citealp[arXiv Proposition~4.1]{DHH-13}),
and is envy-free \citep[arXiv Theorem~4.1(e)]{DHH-13}.
\end{description}

\section{Hyperbolic Budget Clinching and Main Result}
\label{sec:main}

Set $b = \tfrac{1}{e-2}$ and $A = 1+b = \tfrac{e-1}{e-2}$, and define the {\em shifted hyperbolic density} on $[0,A]$ by
\[
  \fstar(\alpha) = \frac{1}{\alpha+b} \qquad (\alpha\in[0,A]).
\]
It is easy to check that $\int_0^A\fstar(\alpha)\,d\alpha = \ln((A+b)/b) = \ln e = 1$ and $\expect[\fstar]{\alpha} =
\int_0^A\frac{\alpha}{\alpha+b}\,d\alpha = A - b\ln e = A - b = 1$.

\paragraph{Proof Overview.}
Fix a valuation profile $\vals$, and write $\alloci^\alpha(\vals):=\alloci(\vals;\alpha\budget)$,
$\pricei^\alpha(\vals):=\pricei(\vals;\alpha\budget)$, and $\kappa_\alpha:=\kappa(\alpha\budget)$ for the clinching
outcome and cutoff at virtual budget $\alpha\budget$. Fix a sorted feasible envy-free allocation $\allocs^*$ and any
target $t\in(0,\alloci[1]^*]$. For any height $y\in(0,t)$, if the top agent's allocation $\alloci[1]^\alpha$ falls to or
below $y$, then the cutoff $\kappa_\alpha$ must reach some rank $j(y)$ where $\allocs^*$ also falls to or below $y$.
Property~{\bf (F3)} then forces $\alpha\budget\le\vali[j(y)]y$, so the set $E_y$ of scales with $\alloci[1]^\alpha\le y$
has total length at most $y\,\vali[j(y)]/\budget$. Integrating $|E_y|/y$ over $y\in(0,t)$ cancels the factor $y$ cleanly
and converts the benchmark payment constraint $\pricei[1]^{\min}(\allocs^*)\le\budget$ into the unweighted bound
$\int_0^\infty\logp(t/\alloci[1]^\alpha)\,d\alpha\le 1$ (Lemma~\ref{lem:log-budget}), before any density $f$ is chosen.

To turn this bound into a worst-case lower bound on $\int_0^A f(\alpha)e^{-z(\alpha)}\,d\alpha$ over all $z\ge 0$ with
$\int z\le 1$, we pick a density $f(\alpha)=C/(\alpha+b)$ and a reference function
$z_0(\alpha)=\ln\bigl(\frac{A+b}{\alpha+b}\bigr)$ on $[0,A]$ so that the weighted slope magnitude
$f(\alpha)e^{-z_0(\alpha)}=C/(A+b)$ is constant across $[0,A]$ (meaning only $\int z$ enters the linear lower bound on
$e^{-z}$). Choosing $z_0$ to use the full logarithmic budget $\int_0^A z_0(\alpha)\,d\alpha = 1$, integration by parts
gives
\[
  1 = \int_0^A \ln\!\left(\frac{A+b}{\alpha+b}\right) d\alpha
  = \Bigl[\alpha\ln\!\left(\frac{A+b}{\alpha+b}\right)\Bigr]_0^A + \int_0^A\frac{\alpha}{\alpha+b}\,d\alpha
  = \int_0^A\frac{\alpha}{\alpha+b}\,d\alpha.
\]
The unit-mean condition $C\int_0^A\frac{\alpha}{\alpha+b}\,d\alpha = 1$ therefore forces $C=1$. Unit total mass then
gives $\ln((A+b)/b)=1$, and the mean condition gives $A-b=1$, yielding $b=\frac{1}{e-2}$ and $A=1+b$.

\begin{definition}[Hyperbolic Budget Clinching]
\label{def:hbc}
Given reported values $\vals\in\reals_{\ge 0}^n$, position weights $\wals$, and common public budget $\budget>0$, the
mechanism $\mech$ outputs the fractional allocation and deterministic payment vector
\[
  \avalloci(\vals) = \int_0^A \alloci^\alpha(\vals)\,\fstar(\alpha)\,d\alpha,
  \qquad
  \avpricei(\vals) = \int_0^A \pricei^\alpha(\vals)\,\fstar(\alpha)\,d\alpha
  \qquad (i=1,\dots,n).
\]
\end{definition}

\begin{proposition}
\label{prop:econ}
For every $n\ge 2$, position environment $\wals$, and common budget $\budget>0$, the allocation $\avallocs(\vals)$ lies
in $\poly$, and $\mech$ is IC, IR, BR, envy-free, and has non-negative payments ($0\le\avpricei(\vals)\le\budget$ for
all $i$ and $\vals$).
\end{proposition}

\begin{proof}
Fix $\valsmi$, a true value $v\ge 0$, and any report $r\ge 0$. For every $\alpha\in[0,A]$, property~{\bf (F4)} gives
$\allocs^\alpha(\vals)\in\poly$ and $0\le\pricei^\alpha(v,\valsmi),\,\pricei^\alpha(r,\valsmi)\le\alpha\budget$. Because
both payments are at most the virtual budget $\alpha\budget$, fixed-budget IC gives the ordinary real inequality
\[
  v\,\alloci^\alpha(v,\valsmi)-\pricei^\alpha(v,\valsmi) \ge v\,\alloci^\alpha(r,\valsmi)-\pricei^\alpha(r,\valsmi).
\]
Integrating against the probability density $\fstar(\alpha)$ on $[0,A]$ preserves this inequality, as well as IR, EF,
non-negative payments, and feasibility in the convex set $\poly$. Moreover, for every agent $i$ and every profile
$\vals$,
\[
  0 \le \avpricei(\vals) \le \int_0^A (\alpha\budget)\,\fstar(\alpha)\,d\alpha = \budget\,\expect[\fstar]{\alpha} = \budget,
\]
so every payment respects the true budget $\budget$ and the integrated inequality gives IC under the budget $\budget$.
Note that charging the single averaged payment $\avpricei$ is essential: picking one random $\alpha\sim\fstar$ and
charging $\pricei^\alpha(\vals)$ can exceed $\budget$ when $\alpha>1$ (e.g., on one item with $\vals=(10,2)$,
$\budget=1$, and $\alpha=1.5$, the top agent pays $1.5$).
\end{proof}

We now prove the logarithmic budget inequality and our main welfare theorem.

\begin{lemma}
\label{lem:log-budget}
Fix sorted values $\vali[1]\ge\dots\ge\vali[n]\ge 0$, position weights $\wals$, and $\budget>0$. Let
$\allocs^*=(\alloci[1]^*\ge\dots\ge\alloci[n]^*\ge 0)$ be any sorted feasible envy-free allocation
($\allocs^*\in\poly$, $\pricei[1]^{\min}(\allocs^*)\le\budget$). For every $t\in(0,\alloci[1]^*]$,
\[
  \int_0^\infty \logp\!\left(\frac{t}{\alloci[1]^\alpha}\right) d\alpha \le \frac{\pricei[1]^{\min}(\allocs^*)}{\budget} \le 1,
\]
where $\alloci[1]^\alpha:=\alloci[1](\vals;\alpha\budget)$ and $\logp(u):=\max(0,\ln u)$.
\end{lemma}

\begin{proof}
Since $\wali[1]>0$, we have $W_n>0$, and~{\bf (F2)} gives $\alloci[1]^\alpha\ge W_{\kappa_\alpha}/\kappa_\alpha\ge W_n/n>0$
for all $\alpha>0$. For $y\in(0,t)$, let $E_y=\{\alpha>0:\alloci[1]^\alpha\le y\}$. If $y<\alloci[n]^*$, then
$E_y=\emptyset$ because $\alloci[n]^*\le W_n/n\le\alloci[1]^\alpha$. For all $y\in[\alloci[n]^*,\alloci[1]^*)$,
define $j(y):=\min\{j\ge 2:\alloci[j]^*\le y\}$, which is well-defined and satisfies $\alloci[j(y)]^*\le y<\alloci[j(y)-1]^*$.

Take any $y\in(0,t)$ with $y\ge\alloci[n]^*$ and any $\alpha\in E_y$. We cannot have $\kappa_\alpha=1$, since then
$\alloci[1]^\alpha=\wali[1]\ge\alloci[1]^*>y$. Thus $\kappa_\alpha\ge 2$, and~{\bf (F2)} together with feasibility of
$\allocs^*$ gives
\[
  \alloci[\kappa_\alpha]^* \le \frac{1}{\kappa_\alpha}\sum_{i=1}^{\kappa_\alpha}\alloci^* \le \frac{W_{\kappa_\alpha}}{\kappa_\alpha} \le \alloci[1]^\alpha \le y.
\]
By minimality of $j(y)$, we have $\kappa_\alpha\ge j(y)$, and therefore $\vali[\kappa_\alpha]\le\vali[j(y)]$.
Applying~{\bf (F3)} yields
\[
  \alpha\budget \le \vali[\kappa_\alpha]\,\alloci[1]^\alpha \le \vali[j(y)]\,y \quad\Longrightarrow\quad |E_y| \le \frac{y\,\vali[j(y)]}{\budget},
\]
where $|E_y|$ is the total length (Lebesgue measure) of $E_y$. Because $\alloci[1]^\alpha$ is piecewise continuous in
$\alpha$ with finitely many pieces, we can write $\logp(t/\alloci[1]^\alpha)=\int_0^t\ind{\alloci[1]^\alpha\le y}\,\frac{dy}{y}$
and exchange the order of integration (by Tonelli's theorem, as the integrand is non-negative):
\begin{align*}
  \int_0^\infty\logp\!\left(\frac{t}{\alloci[1]^\alpha}\right)d\alpha
  &= \int_0^t\frac{|E_y|}{y}\,dy
   \le \frac{1}{\budget}\int_{\alloci[n]^*}^{\alloci[1]^*}\vali[j(y)]\,dy \\
  &= \frac{1}{\budget}\sum_{k=1}^{n-1}\vali[k+1](\alloci[k]^*-\alloci[k+1]^*)
   = \frac{\pricei[1]^{\min}(\allocs^*)}{\budget} \le 1,
\end{align*}
where the second-to-last equality uses that $j(y)=k+1$ on every open interval $(\alloci[k+1]^*,\alloci[k]^*)$.
\end{proof}

\begin{theorem}
\label{thm:main}
For every $n\ge 2$, position environment $\wals$, common budget $\budget>0$, and valuation profile
$\vals\in\reals_{\ge 0}^n$, Hyperbolic Budget Clinching $\mech$ guarantees, under the fixed tie order,
\[
  \sum_{i=1}^j\avalloci(\vals) \ge \left(1-\frac{1}{e}\right)\sum_{i=1}^j\alloci^*
  \qquad \text{for every } j\in\{1,\dots,n\}
\]
and every sorted feasible envy-free allocation $\allocs^*$. Thus,
\[
  \sum_{i=1}^n \vali\avalloci(\vals) \ge \left(1-\frac{1}{e}\right)\EFOW(\vals,\wals,\budget),
\]
an approximation ratio of at most $\frac{e}{e-1}\approx 1.582$.
\end{theorem}

\begin{proof}
Index agents in monotone non-increasing order under the fixed tie order and let $\allocs^*$ be any sorted feasible
envy-free allocation. Fix $j\in\{1,\dots,n\}$ and set $t_j=\frac{1}{j}\sum_{i=1}^j\alloci^*$. If $t_j=0$, the prefix
inequality holds trivially. Otherwise $0<t_j\le\min(\alloci[1]^*,W_j/j)$, so~{\bf (F1)} gives, for every $\alpha>0$,
\[
  \frac{\frac{1}{j}\sum_{i=1}^j\alloci^\alpha}{t_j}
  = \frac{\min(\alloci[1]^\alpha,W_j/j)}{t_j}
  \ge \min\!\left(\frac{\alloci[1]^\alpha}{t_j},\,1\right)
  = e^{-z_j(\alpha)},
\]
where $z_j(\alpha):=\logp(t_j/\alloci[1]^\alpha)\ge 0$. By Lemma~\ref{lem:log-budget}, $\int_0^A z_j(\alpha)\,d\alpha\le 1$.

Set $z_0(\alpha):=\logp\bigl(\frac{A+b}{\alpha+b}\bigr)$ and $\lambda:=(A+b)^{-1}$, so that $\fstar(\alpha)e^{-z_0(\alpha)}=\lambda$ for all $\alpha\in[0,A]$. Using $e^{-z}\ge e^{-z_0}(1+z_0-z)$ (which follows from $e^u\ge 1+u$ with $u=z_0-z$), we have for every $\alpha\in[0,A]$:
\[
  \fstar(\alpha)\,e^{-z_j(\alpha)} \ge \lambda\!\left(1+z_0(\alpha)-z_j(\alpha)\right).
\]
Integrating over $\alpha\in[0,A]$ and noting that $\int_0^A z_0(\alpha)\,d\alpha = \int_0^A\ln\frac{A+b}{\alpha+b}\,d\alpha = A-b\ln\frac{A+b}{b} = A-b = 1$, we get
\[
  \frac{\frac{1}{j}\sum_{i=1}^j\avalloci}{t_j}
  \ge \int_0^A \fstar(\alpha)\,e^{-z_j(\alpha)}\,d\alpha
  \ge \lambda\!\left(A+1-\int_0^A z_j(\alpha)\,d\alpha\right)
  \ge \lambda A = \frac{A}{A+b} = 1-\frac{1}{e}.
\]
Multiplying by $jt_j$ proves $\sum_{i=1}^j\avalloci\ge(1-e^{-1})\sum_{i=1}^j\alloci^*$ for every $j$. From here, since
$\vals$ is monotone non-increasing (so $\vali[j]-\vali[j+1]\ge 0$), we have
\[
  \sum_{i=1}^n\vali\avalloci
  = \sum_{j=1}^n(\vali[j]-\vali[j+1])\sum_{i=1}^j\avalloci
  \ge \left(1-\frac{1}{e}\right)\sum_{j=1}^n(\vali[j]-\vali[j+1])\sum_{i=1}^j\alloci^*
  = \left(1-\frac{1}{e}\right)\sum_{i=1}^n\vali\alloci^*. \qedhere
\]
\end{proof}

\section{Optimality of \texorpdfstring{$\fstar$}{f*} and a Near-Tight Example}
\label{sec:tight}

We now show that $\fstar$ is uniquely optimal for the optimization problem arising from Lemma~\ref{lem:log-budget}, and
that the worst-case ratio of $\mech$ is within $0.76\%$ of $\frac{e}{e-1}$.

\begin{proposition}
\label{prop:unique}
Among all probability densities $f$ on $[0,\infty)$ with $\int_0^\infty\alpha f(\alpha)\,d\alpha=1$, the shifted
hyperbolic density $\fstar$ (extended by $0$ outside $[0,A]$) is the unique maximizer (up to sets of measure zero) of
\[
  \Phi(f) := \inf\left\{\int_0^\infty f(\alpha)\,e^{-z(\alpha)}\,d\alpha \;:\; z\ge 0,\; \int_0^\infty z(\alpha)\,d\alpha \le 1\right\},
\]
giving $\Phi(\fstar)=1-e^{-1}$.
\end{proposition}

\begin{proof}
The proof of Theorem~\ref{thm:main} shows $\Phi(\fstar)\ge 1-e^{-1}$. On the other hand, take
$z_0(\alpha)=\logp\bigl(\frac{A+b}{\alpha+b}\bigr)\ge 0$, which satisfies
$\int_0^\infty z_0(\alpha)\,d\alpha=\int_0^A\ln\frac{A+b}{\alpha+b}\,d\alpha=1$. For any unit-mean density $f$ on
$[0,\infty)$,
\[
  \Phi(f) \le \int_0^\infty f(\alpha)\,e^{-z_0(\alpha)}\,d\alpha
  = \int_0^\infty f(\alpha)\min\!\left(1,\,\frac{\alpha+b}{A+b}\right)d\alpha
  \le \int_0^\infty f(\alpha)\,\frac{\alpha+b}{A+b}\,d\alpha
  = \frac{1+b}{A+b} = 1-\frac{1}{e}.
\]
Thus $\Phi(\fstar)=1-e^{-1}$. For any maximizer $f$ with $\Phi(f)=1-e^{-1}$, equality in the second inequality above
forces $f(\alpha)=0$ almost everywhere on $(A,\infty)$ (where $\frac{\alpha+b}{A+b}>1$). Moreover, $z_0$ must minimize
$z\mapsto\int_0^A f(\alpha)e^{-z(\alpha)}\,d\alpha$ over all $z\ge 0$ with $\int_0^A z\le 1$. On any closed interval
$[a_1,a_2]\subset(0,A)$, $z_0$ is strictly bounded away from $0$, so for any bounded measurable function $\eta$
supported on $[a_1,a_2]$ with $\int_{a_1}^{a_2}\eta=0$, the perturbation $z_0+\varepsilon\eta$ remains valid for all
sufficiently small $|\varepsilon|$. Differentiating under the integral at $\varepsilon=0$ gives
$\int_{a_1}^{a_2} f(\alpha)e^{-z_0(\alpha)}\eta(\alpha)\,d\alpha=0$ for all such $\eta$, forcing
$f(\alpha)e^{-z_0(\alpha)}=f(\alpha)\frac{\alpha+b}{A+b}$ to be constant almost everywhere on $[a_1,a_2]$, and hence on
all of $(0,A)$. Therefore $f(\alpha)=c(\alpha+b)^{-1}$ almost everywhere on $[0,A]$, and $\int_0^A f=1$ uniquely gives
$f=\fstar$.
\end{proof}

Lastly, we establish a lower bound for this mechanism, showing that our approximation ratio above is almost tight.
\begin{proposition}
\label{prop:neartight}
For $n\ge 3$ and $H>2$, consider $\budget=1$, position weights $\wals=(1,\frac{1}{2},\dots,\frac{1}{2},0)$, and values
$\vals=(H,2,\dots,2)$. In the joint limit $n\to\infty$ with $H/n\to\infty$, the approximation ratio
$\EFOW(\vals,\wals,1)/\Welf(\mech)$ of Hyperbolic Budget Clinching converges to $1.56998393\ldots\approx 1.570$, within
$0.76\%$ of $\frac{e}{e-1}$.
\end{proposition}

\begin{proof}
Here $W_j=\frac{j+1}{2}$ for $1\le j<n$ and $W_n=\frac{n}{2}$. For any feasible envy-free allocation $\allocs^*$, the
payment constraint gives $2(\alloci[1]^*-\alloci[n]^*)\le\pricei[1]^{\min}(\allocs^*)\le 1$, so
$\alloci[i]^*\ge\alloci[n]^*\ge\alloci[1]^*-\frac{1}{2}$ for all $i\ge 2$; summing over $i=1,\dots,n$ and using
$\sum_{i=1}^n\alloci^*\le W_n=\frac{n}{2}$ gives $n\alloci[1]^*\le n-\frac{1}{2}$, and thus
$\alloci[1]^*\le 1-\frac{1}{2n}$. Setting $\alloci[1]^*=1-\frac{1}{2n}$ and
$\alloci[2]^*=\dots=\alloci[n]^*=\frac{1}{2}-\frac{1}{2n}$ satisfies all prefix constraints and
$\pricei[1]^{\min}(\allocs^*)=1$, giving $\EFOW=n+(H-2)(1-\frac{1}{2n})$.

Now evaluate $\clinch(\vals;\alpha)$ for $\alpha\in(0,A]$. Direct calculation of the VCG tail payments gives $P_n=0$,
$P_j=1$ for $2\le j<n$, and $P_1=2$, so $B_n=0$, $B_{n-1}=\frac{n}{n-1}$, and $B_1=2$.
\begin{itemize}
\item For $\alpha\in(0,\frac{n}{n-1}]$, we have $\kappa_\alpha=n$. All $n$ agents stay active up to clock price
$\vali[n]=2$ with supply $W_n=\frac{n}{2}$ and budget $\alpha$. By \citet[arXiv Appendix~A, Lemma~A.2]{DHH-13},
continuous clinching starts at clock price $p_0=\frac{2(n-1)\alpha}{n}\le 2$ and leaves residual supply
$\frac{n}{2}(p_0/2)^n$ at price $2$, which is split equally among the top $n-1$ agents, giving
\[
  \alloci[1]^\alpha = \frac{1}{2} + \frac{1}{2(n-1)}\!\left(\frac{(n-1)\alpha}{n}\right)^n.
\]
\item For $\alpha\in(\frac{n}{n-1},2]$, at any clock price $p\in(0,2)$, all $n$ agents are active and
$(n-1)\frac{\alpha}{p}>\frac{n}{2}=W_n=W_{n-1}$, so by \citet[arXiv Lemma~A.1]{DHH-13} no clinching occurs below price
$2$. Because $\wali[n]=0$ and $\vali[2]=\dots=\vali[n]=2$, every unit acquired by agent~$1$ is clinched at price $2$,
while $\alpha\le B_1$ implies $\pricei[1]^\alpha=\alpha$; therefore $\alloci[1]^\alpha=\frac{\alpha}{2}$.
\item For $\alpha\in(2,A]$, we have $\alpha>B_1$, so VCG gives $\alloci[1]^\alpha=1$.
\end{itemize}
As $n\to\infty$, $\alloci[1]^\alpha\to\min\bigl(1,\max(\frac{1}{2},\frac{\alpha}{2})\bigr)$ pointwise on $(0,A]$. Since
$0\le\alloci[1]^\alpha\le 1$, taking the limit inside the integral gives
\begin{align*}
  \lim_{n\to\infty}\avalloci[1]
  &= \int_0^1\frac{1/2}{\alpha+b}\,d\alpha + \int_1^2\frac{\alpha/2}{\alpha+b}\,d\alpha + \int_2^A\frac{1}{\alpha+b}\,d\alpha \\
  &= \frac{1}{2}+\frac{1}{2}\ln\frac{1+b}{b}-\frac{b}{2}\ln\frac{2+b}{1+b}+\ln\frac{A+b}{2+b}
   = 0.63694919\ldots.
\end{align*}
Because $\sum_{i=1}^n\avalloci=W_n=\frac{n}{2}$, we have $\Welf(\mech)=n+(H-2)\avalloci[1]$. Taking $n\to\infty$
jointly with $H/n\to\infty$ gives the limiting ratio $1/0.63694919\ldots = 1.56998393\ldots\approx 1.570$.
\end{proof}

\paragraph{Open Question.}
Proposition~\ref{prop:unique} proves optimality of $\fstar$ for the relaxed bound $\Phi(f)$, while
Proposition~\ref{prop:neartight} shows that $\mech$ itself cannot beat $1.570$. It remains open whether another
unit-mean distribution over virtual budgets can achieve a better uniform worst-case ratio on actual clinching instances,
or what the tight approximation ratio is across all IC, IR, BR position auctions with a common public budget.

\section*{Acknowledgments and Disclosure}
This paper builds on earlier work I did with Nikhil Devanur and Jason Hartline~\citep{DHH-13}. I had been thinking about
this approach for a long time, but never quite found the time to write it up properly. I developed the approach and the
original proof, and wrote the first draft. I used AI tools to help verify and strengthen the proof, develop an improved
lower bound, perform numerical checks on synthetic auction instances, and proofread the manuscript. I take full
responsibility for the results presented here.

\bibliographystyle{apalike}
\bibliography{refs}

@inproceedings{DHH-13,
  author    = {Nikhil R. Devanur and Bach Q. Ha and Jason D. Hartline},
  title     = {Prior-Free Auctions for Budgeted Agents},
  booktitle = {Proceedings of the 14th ACM Conference on Electronic Commerce (EC '13)},
  pages     = {287--304},
  year      = {2013},
  note      = {Full version: arXiv:1212.5766}
}

@article{DLN-12,
  author  = {Shahar Dobzinski and Ron Lavi and Noam Nisan},
  title   = {Multi-unit Auctions with Budget Limits},
  journal = {Games and Economic Behavior},
  volume  = {74},
  number  = {2},
  pages   = {486--503},
  year    = {2012},
  note    = {Preliminary version in FOCS '08}
}

@inproceedings{DPL-14,
  author    = {Shahar Dobzinski and Renato {Paes Leme}},
  title     = {Efficiency Guarantees in Auctions with Budgets},
  booktitle = {Proceedings of the 41st International Colloquium on Automata, Languages, and Programming (ICALP '14)},
  pages     = {392--404},
  year      = {2014},
  note      = {arXiv:1304.7048}
}

@article{GMP-15,
  author  = {Gagan Goel and Vahab Mirrokni and Renato {Paes Leme}},
  title   = {Polyhedral Clinching Auctions and the {AdWords} Polytope},
  journal = {Journal of the ACM},
  volume  = {62},
  number  = {3},
  pages   = {18:1--18:27},
  year    = {2015},
  note    = {Preliminary version in STOC '12; arXiv:1201.0404}
}

\end{document}